\documentclass[aps,prb,twocolumn,superscriptaddress,floatfix,nofootinbib]{revtex4-2}
\usepackage{amsmath,amssymb,bm}
\usepackage{graphicx}
\usepackage[colorlinks=true,linkcolor=blue,citecolor=blue,urlcolor=blue]{hyperref}

\newcommand{\fig}[2]{\includegraphics[width=#2]{#1}}

\begin{document}

\title{Paramagnon-induced triplet superconductivity in three- and two-dimensional Fermi liquids:\\ self-energy suppression of the pairing scale}

\author{Sankar Das Sarma}
\affiliation{Condensed Matter Theory Center and Joint Quantum Institute, Department of Physics, University of Maryland, College Park, Maryland 20742, USA}

\date{\today}

\begin{abstract}
We solve the frequency-dependent Eliashberg problem for spin-triplet pairing mediated by Stoner-enhanced paramagnons in a three-dimensional Fermi liquid, using the full Lindhard response and retaining the normal self-energy generated by the same interaction. The goal is to determine what the conventional paramagnon paradigm predicts for the transition temperature when nothing is fitted to experiment. We find that the normal-state renormalization, which enters with a larger spin weight than the triplet pairing kernel, suppresses the transition temperature by many orders of magnitude, that the suppression cannot be undone by enlarging the frequency window of the pairing equation, and that the transition temperature passes through a maximum as the magnetic instability is approached. We then work out what the same structure implies in two dimensions, with rhombohedral graphene as the application, and show that the ingredients controlling the suppression in three dimensions are present or stronger there, and that the parabolic-band paramagnon supplies no $p$-wave attraction in two dimensions at any frequency.
\end{abstract}

\maketitle

\section{Introduction}

The paramagnon description of nearly ferromagnetic Fermi liquids \cite{Doniach1966,Berk1966} leads naturally to spin-triplet pairing: ferromagnetic spin fluctuations are attractive in the triplet channel and repulsive in the singlet channel, and the $p$-wave state is the lowest odd angular momentum \cite{Layzer1971,Nakajima1973,Anderson1973}. For liquid $^3$He this is the standard qualitative explanation of superfluidity. The quantitative question is different. The same exchange-enhanced fluctuations that produce the triplet attraction also renormalize the normal propagator, and they do so with a larger spin weight. Whether a realistic transition temperature survives this renormalization is the question we address, and we address it without fitting anything to the measured $T_c$.

Levin and Valls \cite{Levin1978} solved the strong-coupling paramagnon pairing problem for this same model, with the full Lindhard function and the normal self-energy included, and found that the self-energy reduces the transition temperature by orders of magnitude relative to the unrenormalized estimates; in a second paper \cite{Levin1979} they generalized the interaction to a phenomenological spin-plus-density form. Their calculation and the present one are compared in detail in Sec.~\ref{sec:LV}. Fay and Appel \cite{Fay1980} found the competition between fluctuation-induced attraction and normal renormalization in the related problem of $p$-wave pairing in an itinerant ferromagnet. Monthoux and Lonzarich \cite{Monthoux1999,Monthoux2001} solved Eliashberg equations with a phenomenological spin-fluctuation propagator in two and three dimensions and found triplet transition temperatures that are a small fraction of the spin-fluctuation energy. Near a ferromagnetic quantum critical point the thermal part of the self-energy does not cancel against the pairing kernel for triplet pairing, and this suppresses or preempts the triplet transition \cite{Roussev2001,Chubukov2003}. The present calculation belongs to this line of work. What it adds is a complete frequency-dependent solution with the microscopic three-dimensional Lindhard function, with every parameter specified in advance, with the normal self-energy computed from the same kernel, and with an explicit separation of the three things that are usually entangled: the strength of the attraction, the strength of the normal renormalization, and the frequency window over which the pairing equation is solved.

The calculation is a numerically converged solution of the one-loop Eliashberg equations for a specified model: one-paramagnon exchange with a fixed Stoner-enhanced Lindhard propagator, the one-loop normal self-energy generated by the same exchange, and a Fermi-surface-projected linearized gap equation. Within that approximation every number below is an output. The normal renormalization $\lambda_Z(0)$ computed below is of order $3$--$13$ in the parameter range of interest; the expansion parameter is therefore large, and the smallness of the crossed-exchange and vertex diagrams at the next order is not established. There is no Migdal theorem here, because the paramagnon is built from the same fermions it pairs, so there is no small ratio analogous to $(m/M)^{1/2}$ that would make those diagrams parametrically small independently of the coupling strength \cite{HertzLevin1976,DasSarma2026}. The consequence is that the exponent of the transition temperature, not only its prefactor, carries an uncomputed correction at the same order as the retained self-energy. At one loop, a transition temperature obtained from the paramagnon pairing kernel without the self-energy that the same kernel generates is wrong by orders of magnitude, and no choice of frequency window repairs it. The one-loop transition temperature itself carries a next-order correction that is identified but not computed.

\section{Model and normalization}
\label{sec:model}

\subsection{Reference Fermi liquid}

We take an isotropic reference dispersion
\begin{equation}
\xi_{\bm k}=\frac{k^2-k_F^2}{2m_b},\qquad E_F=\frac{k_F^2}{2m_b},\qquad v_F=\frac{k_F}{m_b},
\label{eq:disp}
\end{equation}
with $\hbar=k_B=1$. The reference mass $m_b$ defines the starting quasiparticles. The single-spin density of states is
\begin{equation}
N_0=\frac{m_bk_F}{2\pi^2}.
\end{equation}
Temperature, frequency, and momentum are reported in units of $E_F$, $E_F$, and $k_F$, respectively. This convention separates the dimensionless calculation from any physical calibration of the reference Fermi energy.

The dimensionless exchange enhancement parameter is $s$, with $0<s<1$. The static uniform susceptibility of the model is enhanced by $(1-s)^{-1}$. It is useful to write
\begin{equation}
r=1-s.
\end{equation}
The calculation remains on the paramagnetic side.

\subsection{Full imaginary-frequency response}

Define $q=|\bm q|/k_F$ and $u=|\nu|/E_F$. The free response divided by its static uniform value is $L(q,u)$. On the Fermi surface the momentum transfer lies in $0\le q\le 2$. With
\begin{equation}
x=q/2,\qquad y=u/(2q),
\end{equation}
the response on the imaginary axis is
\begin{align}
L(q,u)=\frac12&+\frac{1-x^2+y^2}{8x}\ln\frac{(1+x)^2+y^2}{(1-x)^2+y^2}\nonumber\\
&-\frac{y}{2}\left[\tan^{-1}\frac{1+x}{y}+\tan^{-1}\frac{1-x}{y}\right].
\label{eq:lindhard}
\end{align}
The limits at $q=0$ or $u=0$ are taken continuously with the appropriate order of limits. In particular,
\begin{equation}
L(q,0)=\frac12+\frac{1-q^2/4}{2q}\ln\frac{1+q/2}{1-q/2}.
\label{eq:static}
\end{equation}
Thus $L(0,0)=1$ and $L(2,0)=1/2$. Equation~(\ref{eq:lindhard}) contains the particle-hole continuum through its imaginary-axis representation.

An equivalent expression, useful for independent numerical verification, is
\begin{equation}
L(q,u)=\int_0^1\frac{k\,dk}{2q}\ln\left[1+\frac{8q^3k}{(q^2-2qk)^2+u^2}\right].
\label{eq:integral}
\end{equation}
At high frequency this form avoids subtracting large nearly equal terms in Eq.~(\ref{eq:lindhard}). It also makes the asymptotic behavior explicit:
\begin{equation}
L(q,u)=\frac{4q^2}{3u^2}+O(u^{-4}).
\label{eq:asymp}
\end{equation}
This is the $f$-sum rule. The high-frequency response weights larger momentum transfer more strongly than the static response, and this determines the sign of the projected pairing interaction at high frequency.

\subsection{Paramagnon interaction and spin factors}
\label{sec:spin}

The dimensionless fluctuation-exchange interaction is
\begin{equation}
j(q,u)=\frac{\eta s^2}{2}\,\frac{L(q,u)}{1-sL(q,u)}.
\label{eq:j}
\end{equation}
The dimensional coefficient is $J=j/N_0$. Equation~(\ref{eq:j}), including its factor $1/2$, defines the coupling convention of this paper. The principal calculation uses $\eta=1$. The auxiliary multiplier $\eta$ is used in Sec.~\ref{sec:coupling} to vary the exchange amplitude at fixed fluctuation spectrum.

The model is defined by the Euclidean action
\begin{align}
S=&\sum_{k}\bar\psi_k(-i\omega_n+\xi_{\bm k})\psi_k+\frac12\sum_q\bm\phi_{-q}D^{-1}(q)\bm\phi_q\nonumber\\
&+g\sum_{k,q}\bar\psi_{k+q}\,\bm\sigma\psi_k\!\cdot\!\bm\phi_q,
\label{eq:action}
\end{align}
with a Gaussian vector field $\bm\phi$ whose propagator $D(q)$ is held fixed and chosen so that $g^2D(q,i\nu)=J(q,i\nu)$. Integrating out $\bm\phi$ at tree level gives Eq.~(\ref{eq:Vspin}). The multiplier $\eta$ is $g^2$ in these units, and the Stoner denominator in Eq.~(\ref{eq:j}) is part of the definition of $D$, not something generated by the fermions of Eq.~(\ref{eq:action}). The relation of Eq.~(\ref{eq:action}) to a microscopic Hubbard or Fermi-liquid Hamiltonian goes through the Doniach--Engelsberg construction and the convention of Eq.~(\ref{eq:j}) for the regular part of the interaction; we do not derive it here.

Equation~(\ref{eq:j}) is a single-propagator simplification of the Doniach--Engelsberg--Berk--Schrieffer interaction, in which the parallel-spin (bubble-chain) channel carries $I^2\chi_0/(1-I^2\chi_0^2)$ and the transverse (ladder) channel carries $I^2\chi_0/(1-I\chi_0)$. The two denominators coincide only in their singular parts near $s=1$, where $1-s^2L^2\simeq 2(1-sL)$. The factor $1/2$ in Eq.~(\ref{eq:j}) stands in for this split. The spin-rotation-invariant form adopted here is therefore exact for the singular part of the interaction and a convention for the regular part. All spin ratios quoted below are exact within the model so defined.

The spin-dependent pair interaction is
\begin{equation}
V_{\rm spin}(q,i\nu)=-J(q,i\nu)\,\bm\sigma_1\!\cdot\!\bm\sigma_2 .
\label{eq:Vspin}
\end{equation}
Its triplet matrix element is $-J$ and its singlet matrix element is $+3J$. The normal Fock contraction gives
\begin{equation}
\sum_{a=1}^3\sigma^a\sigma^a=3\,\mathbb{1}.
\label{eq:three}
\end{equation}
The pair and normal kernels therefore differ by a factor of three before any angular projection.

For $\mu=\hat{\bm k}\!\cdot\!\hat{\bm k}'$ and $q=\sqrt{2-2\mu}$, let
\begin{equation}
\lambda_\ell(u)=\frac12\int_{-1}^{1}d\mu\,P_\ell(\mu)\,j\!\left(\sqrt{2-2\mu},u\right).
\label{eq:lambda}
\end{equation}
The triplet $p$-wave kernel is $\lambda_1$ and the normal kernel is
\begin{equation}
\lambda_Z(u)=3\lambda_0(u).
\label{eq:lambdaZ}
\end{equation}
A positive $\lambda_1(0)$ is an attractive $p$-wave interaction. No extra $(2\ell+1)$ multiplies Eq.~(\ref{eq:lambda}) in the gap equation: the angular convolution with a normalized spherical harmonic has eigenvalue exactly $\lambda_\ell$.

\section{Structure of the interaction}
\label{sec:structure}

\subsection{Static attraction}

The static Lindhard function decreases between $q=0$ and $q=2$, from $1$ to $1/2$. Stoner enhancement increases the contrast between small and large momentum transfer. The forward-weighted interaction then has a positive $p$-wave projection. The angular weight is $P_1(\mu)=\mu$: forward scattering contributes positively and backward scattering negatively. The static attraction is the difference between these contributions, while the normal kernel adds them without the sign change.

\begin{figure}
\fig{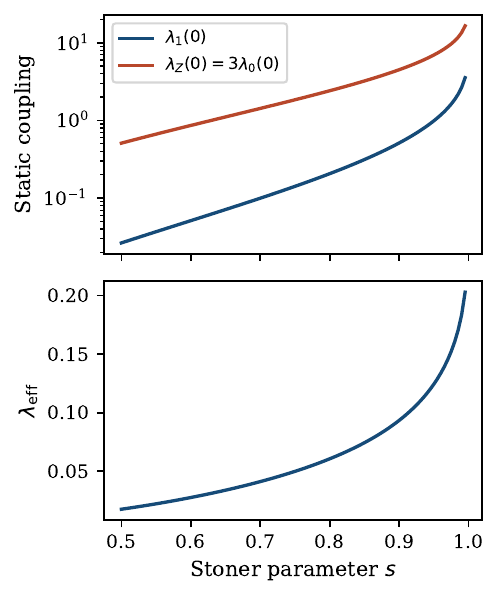}{\columnwidth}
\caption{Static pairing and normal-state couplings. Upper panel: $\lambda_1(0)$ and $\lambda_Z(0)=3\lambda_0(0)$ for the interaction in Eq.~(\ref{eq:j}) with $\eta=1$. Lower panel: the ratio $\lambda_{\rm eff}=\lambda_1(0)/[1+\lambda_Z(0)]$, the inverse of the static pairing exponent. Exchange enhancement increases both channels, but the ratio that enters the exponent remains small.}
\label{fig:static}
\end{figure}

Figure~\ref{fig:static} displays the result. At $s=0.85$, $\lambda_1(0)=0.314$ and $\lambda_Z(0)=3.220$. At $s=0.95$ these become $0.989$ and $6.953$. At $s=0.99$ they are $2.660$ and $13.485$. The corresponding ratios
\begin{equation}
\lambda_{\rm eff}=\frac{\lambda_1(0)}{1+\lambda_Z(0)}
\label{eq:leff}
\end{equation}
are $0.0744$, $0.1244$, and $0.1836$. This ratio is the inverse of the static pairing exponent, Eq.~(\ref{eq:static_tc}) below. A large static attraction does not imply a comparably large pairing eigenvalue once the normal propagator is renormalized; $\lambda_{\rm eff}$ is bounded by $1/3$ even in the limit in which both couplings diverge (Sec.~\ref{sec:magnetic}).

\subsection{Frequency dependence and sign change}

\begin{figure}
\fig{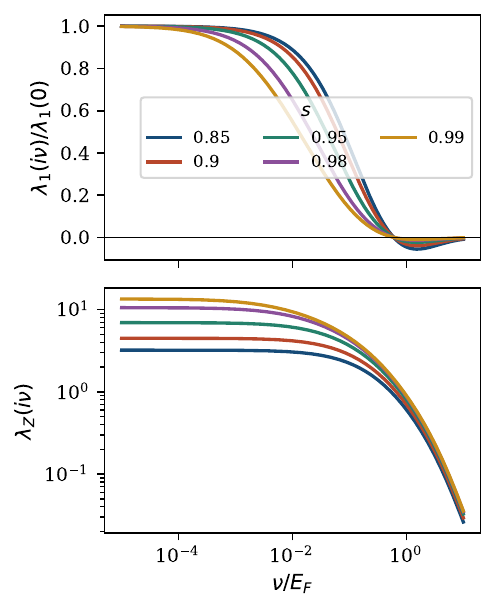}{\columnwidth}
\caption{Frequency-dependent kernels for five exchange enhancements. Upper panel: $p$-wave pairing kernel normalized to its zero-frequency value. Lower panel: normal-state kernel. Frequencies are in units of the reference Fermi energy. The sign change of the pairing kernel is retained in the numerical eigenvalue problem.}
\label{fig:kernels}
\end{figure}

Figure~\ref{fig:kernels} shows the projected kernels. The positive low-frequency part of $\lambda_1$ falls as the energy transfer increases, and at sufficiently high frequency it becomes negative. Equation~(\ref{eq:asymp}) gives
\begin{equation}
j(q,u)\simeq\frac{2\eta s^2q^2}{3u^2},
\end{equation}
and, since $q^2=2(1-\mu)$,
\begin{align}
\lambda_0(u)&\simeq\frac{4\eta s^2}{3u^2},\label{eq:l0hi}\\
\lambda_1(u)&\simeq-\frac{4\eta s^2}{9u^2}.\label{eq:l1hi}
\end{align}
The normal kernel remains positive at all frequencies. The pairing kernel is attractive at low frequency and repulsive at high frequency. Its sign and angular structure must be retained to determine both the eigenvalue and the eigenfunction.

This sign change is why a frequency-dependent solution is required rather than a guessed exponential formula. The gap can change sign between low and high Matsubara frequencies, using the repulsive high-frequency matrix element without reversing its low-frequency attractive component. A static average over the entire interaction would discard this possibility. Conversely, retaining only the low-frequency value overestimates the useful attraction once the frequency window extends beyond the dynamic part of the kernel. Both failures are visible in the window scan of Sec.~\ref{sec:window}.

\subsection{Soft fluctuation scale}
\label{sec:soft}

For $q\ll1$ and $u\ll q$ the response is
\begin{equation}
L(q,u)\simeq1-\frac{q^2}{12}-\frac{\pi u}{4q}.
\label{eq:lowq}
\end{equation}
The Stoner denominator has the form
\begin{equation}
1-sL\simeq r+\frac{sq^2}{12}+\frac{\pi su}{4q}.
\label{eq:HM}
\end{equation}
This is the Hertz--Millis form \cite{Hertz1976,Millis1993} with dynamical exponent $z=3$, and in three dimensions both the stiffness $q^2/12$ and the damping $\pi u/4q$ are outputs of the Lindhard function. Two consequences follow. First, the static forward peak narrows on the momentum scale $q_*\sim\sqrt{12r/s}$. Second, the frequency scale of the softest relevant fluctuations decreases as $r^{3/2}E_F$. Stronger static enhancement and softer dynamics occur together. Equation~(\ref{eq:HM}) is used only to interpret the strong-enhancement regime; all calculations use Eq.~(\ref{eq:lindhard}).

\section{Frequency-dependent pairing equations}
\label{sec:eqs}

\subsection{Normal self-energy}

The normal Green function after Fermi-surface projection is
\begin{equation}
G^{-1}(\xi,i\omega_n)=i\omega_nZ_n-\xi,\qquad\omega_n=(2n+1)\pi T.
\end{equation}
Within the constant-density-of-states energy integration,
\begin{equation}
Z_n=1+\frac{\pi T}{\omega_n}\sum_{m=-\infty}^{\infty}\lambda_Z(|\omega_n-\omega_m|)\,\mathrm{sgn}\,\omega_m .
\label{eq:Z}
\end{equation}
The normal-state sum is never cut off. The background normal liquid is thereby held fixed when the window of the pairing equation is varied, so that the window dependence is a property of the pairing problem alone. Section~\ref{sec:shell} compares the alternative prescription, in which the normal sum is truncated together with the pairing sum.

For $n\ge0$ the sum telescopes exactly:
\begin{equation}
Z_n=1+\frac{\lambda_Z(0)+2\sum_{j=1}^{n}\lambda_Z(2\pi Tj)}{2n+1}.
\label{eq:Ztele}
\end{equation}
This identity removes the subtraction of two large high-frequency tails and reduces the normal self-energy to a finite positive sum. At the lowest Matsubara frequency,
\begin{equation}
Z_0=1+\lambda_Z(0),
\label{eq:Z0}
\end{equation}
independently of temperature within this approximation. The zero-temperature continuous-frequency limit is
\begin{equation}
Z(i\omega)=1+\frac1\omega\int_0^\omega d\nu\,\lambda_Z(\nu).
\label{eq:Zcont}
\end{equation}

The factor $Z$ is the frequency renormalization relative to $m_b$. A momentum-dependent self-energy would also enter the physical effective mass. We report $Z$ directly and do not identify it with the measured $^3$He mass enhancement; this keeps the normalization of $E_F$ fixed throughout. The numerical values $Z_0\simeq4$ at $s=0.85$ and $Z_0\simeq8$ at $s=0.95$ are in the range of the measured $^3$He mass enhancement, but no fit is involved.

\subsection{Pairing window and eigenvalue problem}

The even-frequency triplet gap is $\Delta_nY_{1m}(\hat{\bm k})$. Its linearized equation is
\begin{equation}
Z_n\Delta_n=\pi T\sum_{|\omega_m|<\omega_c}\lambda_1(|\omega_n-\omega_m|)\frac{\Delta_m}{|\omega_m|},\qquad|\omega_n|<\omega_c .
\label{eq:gap}
\end{equation}
The window $\omega_c$ acts on the fermionic Matsubara frequencies. It is not a sharp cutoff on the bosonic transfer frequency: two retained fermions can differ in frequency by almost $2\omega_c$, and the bosonic kernel is always the full function of Eq.~(\ref{eq:j}).

Using $\Delta_{-m-1}=\Delta_m$, one obtains a positive-frequency equation with kernel
\begin{equation}
K^{(\ell)}_{nm}=\lambda_\ell(|\omega_n-\omega_m|)+\lambda_\ell(\omega_n+\omega_m).
\label{eq:K}
\end{equation}
For an uncompressed Matsubara grid define
\begin{equation}
f_n=\sqrt{\frac{\pi TZ_n}{\omega_n}}\,\Delta_n .
\end{equation}
The real symmetric matrix is
\begin{equation}
A^{(\ell)}_{nm}=\frac{\pi TK^{(\ell)}_{nm}}{\sqrt{\omega_nZ_n\omega_mZ_m}} .
\label{eq:A}
\end{equation}
The transition is located by
\begin{equation}
\rho_{\max}\!\left[A^{(1)}(T,\omega_c)\right]=1 .
\label{eq:rho}
\end{equation}
This procedure assumes nothing about the sign structure of the frequency eigenfunction.

The thermal term is where the spin factor acts. In Eq.~(\ref{eq:Z}) the $m=n$ term contributes $\pi T\lambda_Z(0)/|\omega_n|=\lambda_Z(0)/(2n+1)$ to $Z_n$, with $\lambda_Z(0)=3\lambda_0(0)$. In Eq.~(\ref{eq:gap}) the $m=n$ term contributes $\pi T\lambda_1(0)/|\omega_n|$ to the pairing side. For a scalar boson and isotropic $s$-wave pairing the normal and pairing angular projections are the same function, these two contributions are equal, and they cancel exactly in the linearized gap equation; this is why Eliashberg theory for phonons has no thermal pair-breaking term. Here the two projections are different functions, and the difference $\lambda_Z(0)-\lambda_1(0)$ is positive and large: at the lowest Matsubara frequency it acts exactly as a pair-breaking rate $\Gamma=\pi T[\lambda_Z(0)-\lambda_1(0)]$ would. This is the mechanism identified for triplet pairing near a ferromagnetic quantum critical point in Refs.~\cite{Roussev2001,Chubukov2003}; in the present model it is present at every $s$, not only near criticality. Reference~\cite{Chubukov2003} finds that at criticality the system escapes the thermal suppression through a first-order transition into the superconducting state at a higher temperature than the linearized equation gives. The linearized equation solved here cannot see a first-order transition; it locates the second-order instability, and the first-order possibility is not examined here.

\subsection{Fixed fluctuation spectrum}
\label{sec:fixed}

The paramagnon propagator in Eq.~(\ref{eq:j}) is built from the free response $L$, while the fermions in Eqs.~(\ref{eq:Z}) and (\ref{eq:gap}) carry the renormalization $Z$. The model is therefore not self-consistent at the level of the bubble. A conserving treatment would dress the bubble with the same self-energy and with the matching vertex corrections, and the net effect on the paramagnon spectrum is not determined by the self-energy alone. We hold the bubble fixed by construction so that the effect of the self-energy on the pairing problem can be isolated at fixed interaction. Dressing the bubble has not been computed.

\section{Normal renormalization and the pairing scale}
\label{sec:Z}

\begin{figure}
\fig{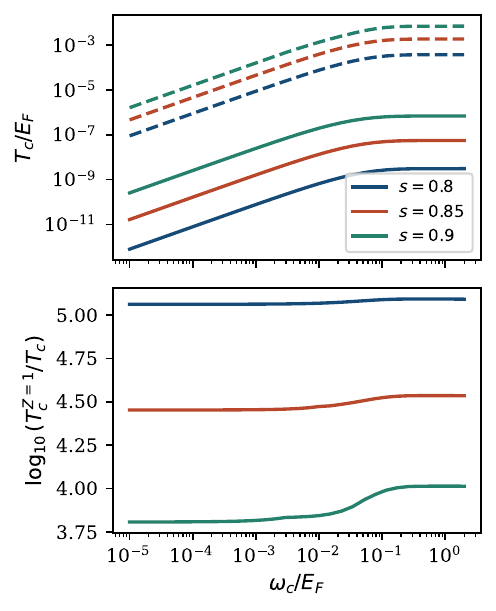}{\columnwidth}
\caption{Effect of normal-state renormalization. Upper panel: full calculation (solid) and the diagnostic calculation with $Z_n=1$ (dashed). Lower panel: logarithm of their ratio. Only moderate enhancements are displayed, for which the $Z=1$ comparison has a resolved transition within the frequency window.}
\label{fig:Zeffect}
\end{figure}

Figure~\ref{fig:Zeffect} compares the calculation with $Z_n$ retained to the same gap equation with $Z_n$ set to unity. Both use exactly the same $\lambda_1(i\nu)$ and the same window, so the comparison isolates the self-energy without changing the attraction.

In the static regime the ratio is transparent,
\begin{equation}
\frac{T_c^{Z=1}}{T_c^{\rm full}}\simeq\exp\!\left[\frac{\lambda_Z(0)}{\lambda_1(0)}\right].
\label{eq:ratio}
\end{equation}
The normal and pairing angular averages differ substantially, so this factor is very large. At $s=0.85$ the static estimate gives an exponent of approximately $10.3$. The full frequency-dependent calculation retains a suppression of more than four orders of magnitude at large window, and at $s=0.80$ the suppression is larger still.

For $s=0.85$ and $\omega_c=2E_F$ the $Z=1$ result is $T_c=1.91\times10^{-3}E_F$. For the illustrative conversion $E_F/k_B=1$~K this is $1.91$~mK, which is the experimental scale of $^3$He. The same interaction with its normal self-energy gives $5.57\times10^{-8}E_F$, or $5.57\times10^{-5}$~mK. A millikelvin scale obtained from the pairing kernel alone does not survive the inclusion of the self-energy that the same kernel generates. Table~\ref{tab:values} gives the full calculation for six values of $s$ and three windows. Between $s=0.80$ and $s=0.99$ the saturated transition temperature changes by four orders of magnitude, and at no value of $s$ does it reach $10^{-4}E_F$.

\begin{table}
\caption{Static couplings and calculated transition temperatures. All transition temperatures are in units of $E_F$. The interaction amplitude is $\eta=1$.}
\label{tab:values}
\begin{ruledtabular}
\begin{tabular}{ccccc}
$s$ & $\lambda_{\rm eff}$ & $\omega_c=0.01E_F$ & $0.1E_F$ & $E_F$\\
\hline
0.80 & 0.0606 & $6.60\times10^{-10}$ & $2.62\times10^{-9}$ & $3.06\times10^{-9}$\\
0.85 & 0.0744 & $1.34\times10^{-8}$ & $4.87\times10^{-8}$ & $5.55\times10^{-8}$\\
0.90 & 0.0934 & $1.97\times10^{-7}$ & $6.25\times10^{-7}$ & $6.91\times10^{-7}$\\
0.95 & 0.1244 & $2.47\times10^{-6}$ & $6.31\times10^{-6}$ & $6.74\times10^{-6}$\\
0.98 & 0.1606 & $1.16\times10^{-5}$ & $2.34\times10^{-5}$ & $2.44\times10^{-5}$\\
0.99 & 0.1836 & $1.97\times10^{-5}$ & $3.48\times10^{-5}$ & $3.59\times10^{-5}$\\
\end{tabular}
\end{ruledtabular}
\end{table}

In this model the relation between the attraction and the normal renormalization is fixed by Eqs.~(\ref{eq:lambda}) and (\ref{eq:lambdaZ}) and cannot be adjusted by a universal coupling constant.

\section{Dependence on the frequency window}
\label{sec:window}

\subsection{Meaning of the window scan}

At fixed $T$, changing $\omega_c$ changes the allowed space of gap functions. With the full normal self-energy held fixed, the smaller matrix in Eq.~(\ref{eq:A}) is a principal submatrix of the larger one. By the Cauchy interlacing theorem the largest eigenvalue is nondecreasing when the window is enlarged, whatever the signs of the individual matrix elements. The transition temperature, defined as the temperature at which the largest eigenvalue crosses unity, is therefore a nondecreasing function of $\omega_c$ when that crossing is unique, which it is in all the calculations reported here, and a negative high-frequency tail of the kernel does not change this. The scan measures how much $T_c$ grows with the window and where the growth stops.

The window in this calculation is a model parameter specifying the retained pair space. A Wilsonian matching calculation would additionally evolve the interaction when high-frequency states are removed. Here the kernel is held fixed so that the dependence on the chosen pair space is measured directly.

\subsection{Linear low-window regime}

\begin{figure}
\fig{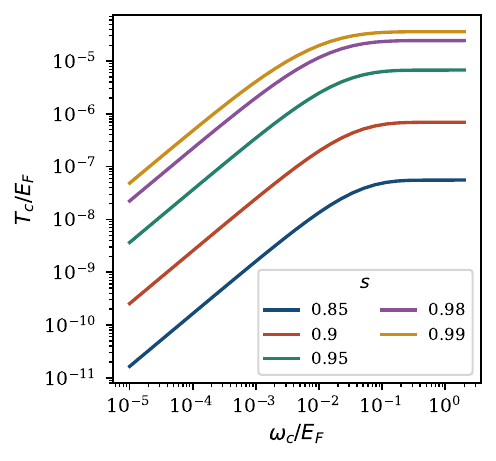}{\columnwidth}
\caption{Calculated transition temperature versus pairing window, including the full normal self-energy. The window is applied to the external and internal fermionic frequencies of the pairing equation; the normal liquid and the paramagnon spectrum are held fixed. A linear low-window regime crosses over to a nearly window-independent plateau.}
\label{fig:cutoff}
\end{figure}

Figure~\ref{fig:cutoff} gives the result. At small $\omega_c$ the transition temperature is proportional to $\omega_c$. When all retained frequencies lie in the nearly static part of the interaction, $\lambda_1\simeq\lambda_1(0)$ and $Z_n\simeq1+\lambda_Z(0)$, and Eq.~(\ref{eq:gap}) reduces to
\begin{equation}
1=\frac{\lambda_1(0)}{1+\lambda_Z(0)}\,\pi T\sum_{|\omega_m|<\omega_c}\frac1{|\omega_m|}.
\end{equation}
For $\omega_c/T\gg1$,
\begin{equation}
T_c^{\rm static}=\frac{2e^\gamma}{\pi}\,\omega_c\exp\!\left[-\frac{1+\lambda_Z(0)}{\lambda_1(0)}\right].
\label{eq:static_tc}
\end{equation}
Equation~(\ref{eq:static_tc}) is recovered by the numerical eigenvalue calculation as the window is reduced, and it has the McMillan form with the one essential difference that the coupling in the numerator of the exponent is $\lambda_Z$ and the coupling in the denominator is $\lambda_1$, which are different functions.

This limit establishes the existence of an instability for every positive window at fixed $s>0$ with $\lambda_1(0)>0$. A low-frequency trial gap gives a logarithmically increasing Rayleigh quotient as $T\to0$, so there is no finite window below which $p$-wave pairing disappears in this model. The scale goes to zero with the window, but the attractive logarithm remains. This differs from a pairing channel in which a finite instantaneous repulsion must first be overcome.

\subsection{Saturation and the characteristic frequency window}

\begin{figure}
\fig{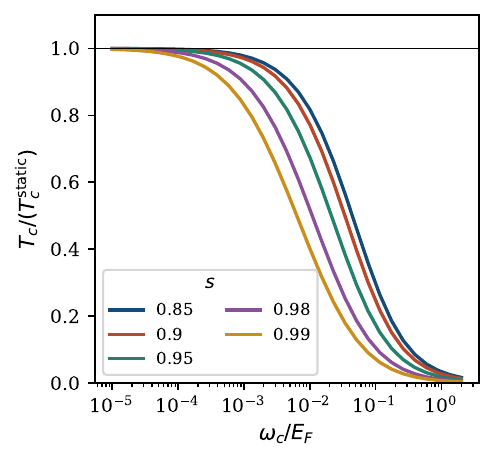}{\columnwidth}
\caption{Ratio of the numerical transition temperature to the static expression, Eq.~(\ref{eq:static_tc}). The ratio approaches unity as the window enters the static regime. Its decrease at larger window measures the effect of the frequency dependence of the interaction and self-energy.}
\label{fig:ratio}
\end{figure}

\begin{figure}
\fig{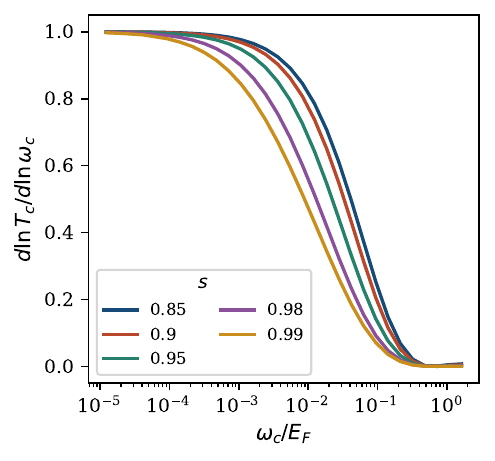}{\columnwidth}
\caption{Logarithmic window sensitivity obtained from neighboring points in the scan. The small-window limit has unit slope, the plateau has vanishing slope. The finite differences are plotted at geometric-mean windows.}
\label{fig:sensitivity}
\end{figure}

When $\omega_c$ reaches the dynamic scale of the attraction the increase in $T_c$ stops. Figure~\ref{fig:ratio} compares the numerical result with Eq.~(\ref{eq:static_tc}). The constant-interaction estimate keeps increasing linearly, whereas the full result saturates. The saturation follows from the decay of the interaction, from its change of sign, and from the redistribution of the frequency eigenfunction. The crossover is also visible in the logarithmic sensitivity
\begin{equation}
S_c=\frac{d\ln T_c}{d\ln\omega_c},
\end{equation}
shown in Fig.~\ref{fig:sensitivity}: $S_c\to1$ at small window and $S_c\to0$ at large window.

There are two regimes. In the first the chosen window sets the pairing scale. In the second the intrinsic dynamics of the paramagnon sets the scale, and the window is irrelevant. The plateau is reached at $\omega_c\sim0.1E_F$ for every $s$ in Table~\ref{tab:values}: at $s=0.95$, raising the window from $0.1E_F$ to $E_F$ changes $T_c/E_F$ from $6.31\times10^{-6}$ to $6.74\times10^{-6}$, and at $s=0.85$ from $4.87\times10^{-8}$ to $5.55\times10^{-8}$. Pushing the window to $2E_F$, the largest value tested, changes the result by less than the difference between $0.1E_F$ and $E_F$. The residual dependence is weak because the kernel has decayed and its large-transfer part has turned repulsive; it is not exactly zero, since two high fermionic frequencies can still have a small transfer. The effective frequency window of the attraction is much smaller than $E_F$, and the saturated pairing scale is set by the exchange enhancement, not by the window. The frequency cutoff is therefore not a source of uncertainty for this problem: the prefactor of the exponential is fixed by the paramagnon spectrum itself and is in any case small.

The approach to saturation is faster at stronger Stoner enhancement because the dominant fluctuations become softer (Sec.~\ref{sec:soft}). A smaller window then captures most of the useful low-frequency attraction. The static normal renormalization grows at the same time, so the interaction is not weakened.

\subsection{Which normal liquid is held fixed}
\label{sec:shell}

A window calculation must specify whether the normal self-energy is also truncated. The principal results use Eq.~(\ref{eq:Z}), leaving the normal liquid fixed. For comparison define a second prescription,
\begin{equation}
Z_n^{\rm shell}=1+\frac{\pi T}{\omega_n}\sum_{0<\omega_m<\omega_c}\Big[\lambda_Z(|\omega_n-\omega_m|)-\lambda_Z(\omega_n+\omega_m)\Big],
\label{eq:Zshell}
\end{equation}
which truncates the normal-state Matsubara sum at the same frequency as the pairing sum.

\begin{figure}
\fig{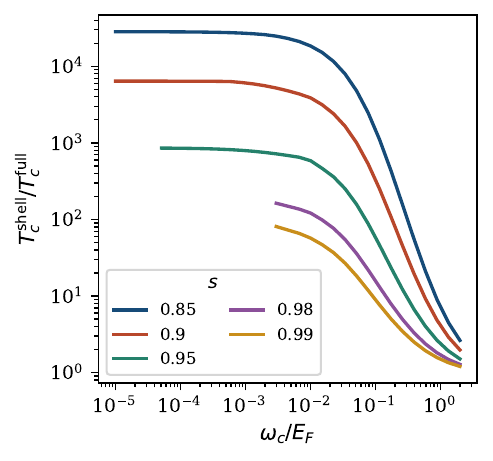}{\columnwidth}
\caption{Effect of truncating the normal self-energy together with the pairing equation. The ratio compares Eq.~(\ref{eq:Zshell}) with the full normal-state sum. Large low-window ratios arise because the shell-only prescription removes most of the normal renormalization. The principal results use the full normal-state sum. At $s=0.98$ and $0.99$ the shell-only transition lies above the upper limit $\omega_c/3.2$ of the temperature search for $\omega_c\lesssim3\times10^{-3}E_F$, so those curves begin only at larger windows.}
\label{fig:shell}
\end{figure}

Figure~\ref{fig:shell} shows the ratio of transition temperatures from the two prescriptions. At small window the difference is large. If the interaction is nearly static over the retained interval, the two terms in Eq.~(\ref{eq:Zshell}) almost cancel and $Z_n^{\rm shell}$ tends to unity, whereas the full sum retains the finite renormalization $Z_0=1+\lambda_Z(0)$. Truncating the normal sum therefore removes the normal-state interaction effect precisely where the pairing kernel appears static. The reason is not an ultraviolet divergence; the complete normal sum is convergent. Its low-frequency limit nevertheless receives information from the frequency variation of the interaction outside an arbitrarily small pair window. A low-energy effective theory that integrates out those states must carry their renormalization into its parameters. Deleting them from the normal sum does not accomplish this matching.

This comparison bears on an ambiguity in phenomenological cutoff calculations. Reducing the allowed pair space and redefining the normal liquid are separate operations, and they lead to opposite impressions about the importance of normal-state effects. Keeping $Z_n$ fixed under the window scan avoids the ambiguity and preserves the variational monotonicity described above.

\section{Exchange enhancement and the magnetic limit}
\label{sec:magnetic}

\begin{figure}
\fig{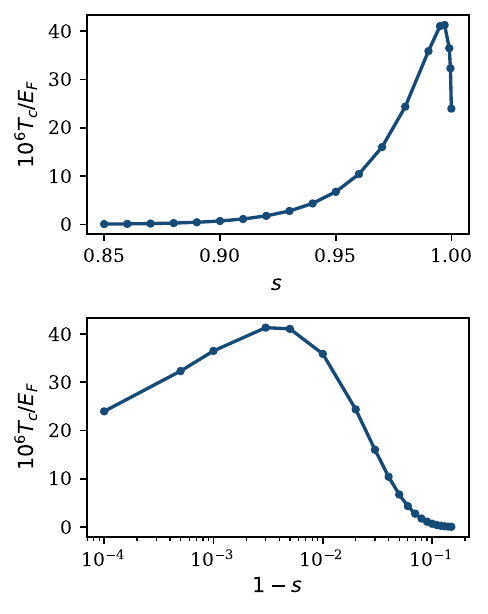}{\columnwidth}
\caption{Transition temperature versus exchange enhancement at $\omega_c=E_F$. The lower panel resolves the approach to the magnetic instability using $r=1-s$. The maximum among the sampled points occurs near $s=0.997$. The reference Fermi energy is the same throughout.}
\label{fig:magnetic}
\end{figure}

Figure~\ref{fig:magnetic} presents the transition temperature at $\omega_c=E_F$ as the magnetic instability is approached. The curve increases rapidly at moderate enhancement, reaches a maximum, and decreases closer to $s=1$. Among the calculated points the maximum occurs near $s=0.997$, where $T_c/E_F\simeq4.13\times10^{-5}$; at $s=0.9999$ it is $2.40\times10^{-5}$.

The turnover has two related origins. First, the low-frequency normal kernel becomes large. Second, the enhanced spectral weight becomes soft. Large static attraction is therefore accompanied by a growing quasistatic scattering contribution. In the positive-frequency gap equation the zero-transfer term is $\lambda_1(0)$ on the diagonal while the normal self-energy contains $3\lambda_0(0)$, and the difference cannot be removed by the cancellation familiar from isotropic pairing with a spin-independent interaction.

As $s\to1^-$ the leading forward singularity enters $\lambda_0$ and $\lambda_1$ with the same angular weight, because $P_1(1)=1$. In three dimensions the singular part of both is $\propto\ln(1/r)$, since the angular measure $d\mu=-q\,dq$ converts $1/(r+sq^2/12)$ into a logarithm. The ratio $\lambda_1/\lambda_0$ tends to unity in its singular part while the normal kernel retains the factor three. The exponent in Eq.~(\ref{eq:static_tc}) therefore tends to $3$ as $s\to1$, and the divergent static attraction is never equivalent to an arbitrarily strong useful triplet attraction. The transition temperature nevertheless turns over, because the soft scale $r^{3/2}E_F$ of Sec.~\ref{sec:soft} goes to zero while the exponent saturates. The calculated $T_c$ falls more slowly than $r^{3/2}$, since finite-frequency fluctuations remain in the full kernel; the asymptotic form of the turnover is not derived here.

The near-critical scan lies outside the range in which the model describes a physical system. The logarithmic growth of $\lambda_Z(0)$ is the three-dimensional $z=3$ self-energy $\Sigma\sim\omega\ln\omega$, which is the marginal Fermi liquid at the ferromagnetic quantum critical point; the model is at the edge of its own consistency there. Further, the clean three-dimensional ferromagnetic transition is generically preempted by a first-order transition driven by the nonanalytic coupling of the order parameter to soft particle-hole modes \cite{Belitz1999}, so $s\to1$ is not a physical limit of a Stoner liquid. The existence of the maximum is consistent with the established competition between fluctuation-induced pairing and normal renormalization in paramagnon calculations \cite{Levin1978,Fay1980} and with the critical-point analyses of Refs.~\cite{Roussev2001,Chubukov2003}.

\section{Frequency eigenfunctions and orbital channels}
\label{sec:eigen}

\begin{figure}
\fig{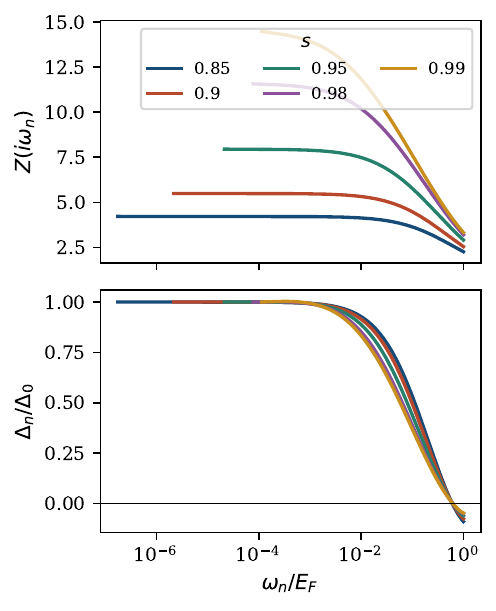}{\columnwidth}
\caption{Normal renormalization and gap eigenfunctions at the calculated transition, with $\omega_c=E_F$. Upper panel: $Z(i\omega_n)$. Lower panel: $\Delta(i\omega_n)/\Delta(i\pi T_c)$. Each curve uses its own calculated transition temperature. The eigenfunctions are obtained directly from the symmetric matrix.}
\label{fig:eigen}
\end{figure}

Figure~\ref{fig:eigen} shows the normal renormalization and the pairing eigenfunction at the transition. The normal renormalization decreases with frequency, as required by Eq.~(\ref{eq:Zcont}), from the value fixed by Eq.~(\ref{eq:Z0}). The gap is concentrated in the low-frequency part of the spectrum and its high-frequency behavior reflects the sign-changing kernel. A change of sign in frequency is allowed in an even-frequency state: even frequency means $\Delta(-i\omega)=\Delta(i\omega)$, not that $\Delta$ must have one sign at all positive frequencies. The numerical diagonalization imposes the first symmetry and not the second restriction.

The eigenfunction explains the plateau of Sec.~\ref{sec:window}. Once the significant low-frequency part is included, adding higher-frequency basis states changes the eigenvalue only weakly; those states accommodate the tail required by the dynamic interaction. The plateau is a property of the eigenfunction, not a numerical saturation caused by a finite matrix.

\begin{figure}
\fig{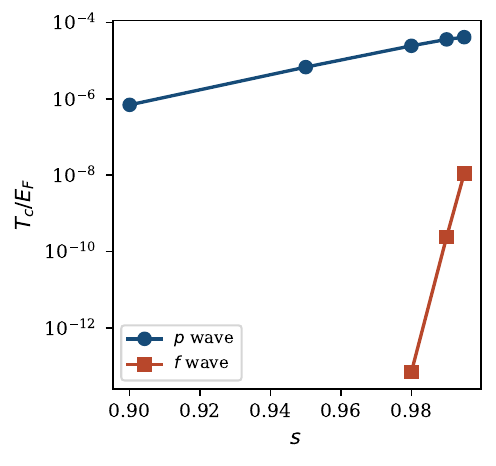}{\columnwidth}
\caption{Calculated $p$- and $f$-wave transition temperatures for the same normal liquid and $\omega_c=E_F$. The $f$-wave roots at $s=0.90$ and $0.95$ lie below the numerical search floor $10^{-22}E_F$ and are not plotted.}
\label{fig:fwave}
\end{figure}

The same calculation can be repeated for any odd orbital angular momentum by replacing $P_1$ in Eq.~(\ref{eq:lambda}). Figure~\ref{fig:fwave} shows the $f$-wave channel, $P_3(\mu)=(5\mu^3-3\mu)/2$, with the identical normal self-energy. The $f$-wave transition is smaller than the $p$-wave transition by $8.6$ orders of magnitude at $s=0.98$, $5.2$ orders at $s=0.99$, and $3.6$ orders at $s=0.995$, and lies below the numerical search floor at $s\le0.95$. The weaker $f$-wave projection enters the exponent, so the difference in $T_c$ is exponentially large, and the $p$-wave channel is the leading instability at every $s$. The three $m$ components of the $p$-wave channel are degenerate in the isotropic normal state; their selection requires the free energy below the transition and does not affect the scalar eigenvalue problem for the onset temperature.

\section{Coupling expansion at fixed fluctuation spectrum and the diagrammatic content of the calculation}
\label{sec:coupling}

The Stoner parameter changes the interaction amplitude, its momentum dependence, and its frequency spectrum simultaneously, so it is not a clean amplitude expansion parameter near the magnetic instability. To isolate the amplitude dependence we retain a fixed $s=0.95$ propagator and vary $\eta$ in Eq.~(\ref{eq:j}). In a fixed Gaussian spin-field description $\eta$ is proportional to the squared fermion-field vertex, so
\begin{equation}
\lambda_1=\eta a,\qquad\lambda_Z=\eta b,
\end{equation}
where $a$ and $b$ are the unscaled kernels. In the low-window static limit the leading-exchange equations give
\begin{equation}
\ln\frac{(2e^\gamma/\pi)\omega_c}{T_c}=\frac1{\eta a(0)}+\frac{b(0)}{a(0)} .
\label{eq:expansion}
\end{equation}
The $1/\eta$ term is the leading weak-coupling exponential. The normal self-energy supplies a finite, $\eta$-independent contribution $b(0)/a(0)=\lambda_Z(0)/\lambda_1(0)$ to the logarithm, which is the exponent of Eq.~(\ref{eq:ratio}).

\begin{figure}
\fig{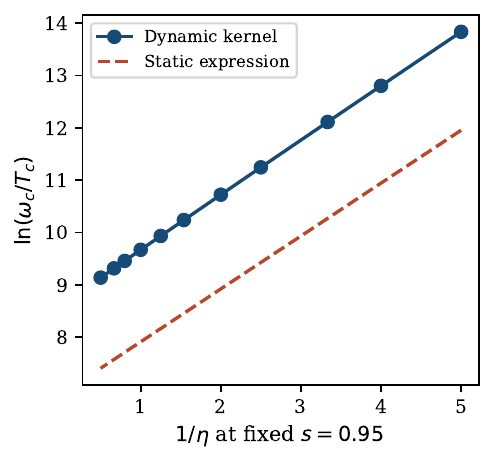}{\columnwidth}
\caption{Amplitude dependence at fixed fluctuation spectrum, $s=0.95$ and $\omega_c=0.1E_F$. Solid: numerical dynamic result. Dashed: static formula. The multiplier $\eta$ scales both the normal and the pairing kernels, isolating amplitude variation from Stoner softening.}
\label{fig:eta}
\end{figure}

Figure~\ref{fig:eta} displays the dynamic calculation. The logarithm of the transition temperature is linear in $1/\eta$ over the smaller-amplitude part of the scan. At larger amplitude, increasing attraction is progressively offset by increasing normal renormalization, and the transition temperature does not grow as the unrenormalized BCS estimate would suggest: doubling $\eta$ from unity to two at this fixed spectrum raises $T_c/E_F$ from $6.31\times10^{-6}$ to $1.07\times10^{-5}$.

The expansion in $\eta$ makes explicit what the calculation contains diagrammatically. Organize the fixed-propagator model as a fermion coupled to a Gaussian vector field with coupling $g$, so that one-paramagnon exchange is of order $g^2$ and $\eta\propto g^2$. The normal self-energy and the anomalous pairing term retained here are the two order-$g^2$ contractions of the same interaction; the Stoner denominator is held fixed and is not reexpanded in $g$. Solving the Eliashberg equation resums the Cooper logarithm with this order-$g^2$ kernel and the order-$g^2$ self-energy in its denominator. It does not generate the order-$g^4$ graphs: the two-loop self-energy, the crossed two-paramagnon pairing vertex, and the vertex corrections to the paramagnon-fermion coupling. Writing the irreducible pairing amplitude as
\begin{equation}
\lambda_{\rm pair}=\eta a+\eta^2c+\cdots,\qquad Z=1+\eta b+\cdots,
\end{equation}
the static reduction gives
\begin{equation}
\frac{Z}{\lambda_{\rm pair}}=\frac1{\eta a}+\frac ba-\frac c{a^2}+O(\eta).
\label{eq:c}
\end{equation}
The normal contribution $b/a$ and the next irreducible pairing contribution $c/a^2$ enter the logarithm at the same order. The present calculation evaluates the former and does not assign a value to the latter. Equation~(\ref{eq:c}) identifies the coefficient that enters at the next order in the static reduction, and no Migdal-type argument is available to make $c$ small: $b$ is already of order $3$--$13$, and there is no parameter in the problem that distinguishes $c$ from $b$ in magnitude \cite{DasSarma2026}. In the fixed-spectrum model of Eq.~(\ref{eq:action}) the expansion in $\eta$ at small $\eta$ is an ordinary perturbation expansion and needs no Migdal theorem; what has no small parameter is the physical problem, in which $\eta$ and $s$ are not independent.

The exponent $b/a=\lambda_Z(0)/\lambda_1(0)$ is $10.3$ at $s=0.85$, $7.0$ at $s=0.95$, and tends to $3$ as $s\to1$; the full exponent $(1+\lambda_Z)/\lambda_1$ is larger. The uncomputed term $c/a^2$ enters this exponent additively. Raising $T_c$ from $10^{-8}E_F$ to $10^{-3}E_F$ at fixed prefactor requires lowering the exponent by $\ln10^5\simeq11.5$, which exceeds the entire one-loop self-energy contribution $b/a=10.3$ at $s=0.85$. A rescue of the paramagnon mechanism at this coupling therefore requires the next-order pairing correction to cancel the one-loop normal renormalization almost completely. No calculation of $c$ exists. The coefficient $c$ is a static weak-coupling reduction of a frequency- and momentum-dependent vertex, and at the physical couplings, where the expansion has no small parameter, terms beyond $c$ can matter as well.

In a weak-coupling expansion a pairing-only calculation gives the leading $1/\eta a$ term of $\ln T_c$ and misses the constant $b/a$; at $s=0.85$--$0.95$ that constant is $7$--$10$, three to four orders of magnitude in $T_c$ from the static exponent alone, and four to five in the full dynamical calculation of Sec.~\ref{sec:Z}.

The absence of a Migdal theorem is a matter of principle. The paramagnon is a particle-hole excitation of the same electrons it is supposed to pair; there is no second species, no mass ratio, and no adiabatic parameter, so the vertex corrections to the paramagnon-fermion coupling carry no parametric suppression relative to the self-energy, a point made for this problem by Hertz, Levin, and B\'eal-Monod in 1976 \cite{HertzLevin1976} and in general in Ref.~\cite{DasSarma2026}. The one limit of the physical problem in which the one-loop treatment becomes controlled is $N\to\infty$, in which the odd-parity transition is suppressed by the factor $N+1$ of Sec.~\ref{sec:2d}. The only controlled result for pairing from a repulsive interaction between identical fermions is that of Kohn and Luttinger \cite{Kohn1965}, which is second order in a weak short-range interaction and gives, in three dimensions and the $\ell=1$ channel, $T_c\propto\exp[-c_{\rm KL}/(k_Fa)^2]$ with a controlled prefactor; in that regime $T_c$ is astronomically small. The paramagnon resummation does not extend this result to strong coupling. It resums one class of diagrams to all orders at a coupling where the omitted classes are of the same size. Liquid $^3$He, with $m^*/m\simeq3$--$6$ \cite{Greywall1986} and $F_0^a\simeq-0.7$, is not in the Kohn--Luttinger regime either. No controlled theory of its transition temperature therefore exists.

The existing theories of $T_c$ in $^3$He are of three kinds. In the first, the coupling $\lambda$ is taken from the measured Landau amplitudes and the cutoff $\omega_c$ either from the measured $T_c$ itself \cite{Patton1975} or, through a phenomenological interaction fitted to the same amplitudes, from the Landau parameters \cite{Levin1979}; such a theory is a parametrization of the measured Fermi-liquid data. In the second, $\lambda$ is taken from the measured amplitudes and $\omega_c$ from a model calculation that has no small parameter; this is the rescaled model of Ref.~\cite{Levin1978}, and it is what the present calculation becomes when its prefactor is combined with a measured $\lambda$, as is done for illustration in Sec.~\ref{sec:LV}. In the third, one experimental input fixes $I$ and everything else is computed; this is the unmodified calculation of Ref.~\cite{Levin1978}, and it fails, giving $m^*/m$ five to six times too large and the wrong pressure dependence. The repair applied in Ref.~\cite{Levin1978}, halving the self-energy part of $Z(\omega)$ and refitting $I$ to the measured $A_1^a$, after which $m^*/m$ agrees with experiment, raises a further objection of principle. The measured mass enhancement is the self-energy to all orders. The pairing kernel in Eliashberg theory is of one loop, and at one loop the normal self-energy and the anomalous self-energy are the two contractions of the same interaction, which is what produces the cancellation of the thermal term for a scalar boson and the ratio $\lambda_Z=3\lambda_0$ here. Inserting the all-orders $Z$ into the denominator of the gap equation while keeping the one-loop $\lambda_1$ in the numerator mixes orders: whatever corrections halve $\lambda_Z(\omega)$ also correct the pairing vertex at the same order, and that correction is not computed. In the notation of Eq.~(\ref{eq:c}) the repair replaces $b$ by $b/2$ and keeps $c=0$, which at the level of the exponent is the assumption $c/a^2=b/2a$ with $c$ never evaluated. The same objection applies to the use of the measured mass to select $s$ in Sec.~\ref{sec:he3}. It is also the objection of Ref.~\cite{DasSarma2026} to fluctuation-exchange theories of superconductivity generally: taking one piece of the problem to all orders, the self-energy through a measured mass or the particle-hole channel through a random-phase or functional-renormalization-group resummation, while keeping the other pieces at lower order, is an unmatched expansion.

\section{Relation to helium-3 and to plasmon pairing}
\label{sec:he3}

For an illustrative reference scale $E_F/k_B=1$~K the maximum sampled value $4.13\times10^{-5}E_F$ corresponds to $0.04$~mK; with $E_F/k_B=5$~K it corresponds to $0.2$~mK. The experimental $^3$He transition is at $1$--$2.5$~mK \cite{Greywall1986}, i.e., $T_c/T_F\sim10^{-3}$ with the quasiparticle Fermi temperature. The present normalization produces a lower scale even near the magnetic instability. Identifying $Z_0$ with the measured $^3$He mass enhancement is an assumption: the momentum dependence of the self-energy is not computed, and the identification mixes one-loop and all-orders quantities (Sec.~\ref{sec:coupling}). If it is made, $Z_0\simeq4$--$6$ selects $s\simeq0.85$--$0.92$ in Fig.~\ref{fig:static}, where Table~\ref{tab:values} and Fig.~\ref{fig:magnetic} give $T_c/E_F=5.6\times10^{-8}$--$1.8\times10^{-6}$. Against the measured $T_c/T_F\simeq2$--$5\times10^{-4}$ with the bare $T_F\simeq5$~K, the discrepancy is two to four orders of magnitude. Normalizing instead to a quasiparticle Fermi energy $E_F^*=E_F/Z_0$ multiplies $T_c/E_F$ by $Z_0$, a factor of at most six, and does not close the gap. Both identifications are assumptions added to the model; the model-only numbers in Table~\ref{tab:values} stand without them.

\subsection{Comparison with Levin and Valls}
\label{sec:LV}

Levin and Valls \cite{Levin1978} solved this problem in 1978 for the Hubbard paramagnon model, and the two calculations should be compared directly. The model, the formalism, and the normalization are the same: a contact interaction $I$ with the full Lindhard function on the imaginary axis, the bare density of states and the bare Fermi temperature as units, zero-temperature Fermi functions, the Matsubara Eliashberg equations with the normal self-energy computed from the same interaction and with the $m=n$ term retained, the symmetrized pair kernel $\lambda(\omega_n-\omega_m)+\lambda(\omega_n+\omega_m)$, and the transition located from the largest eigenvalue of a real symmetric matrix. Their 1979 model \cite{Levin1979}, $\Gamma=-J(q)\,\bm S_1\!\cdot\!\bm S_2+V(q)$ with $J=\tfrac12 I/(1-I\chi_0)$, reduces at $V=0$ to Eq.~(\ref{eq:j}) with the same factor $1/2$. The one difference of definition is that they keep the Doniach--Engelsberg longitudinal and transverse channels separately, with pairing kernel $I^2\chi_0/(1-I^2\chi_0^2)$ and normal kernel $I^2\chi_0/(1-I^2\chi_0^2)+I^3\chi_0^2/(1-I\chi_0)$, whereas Eq.~(\ref{eq:j}) uses the single propagator; the two coincide in their singular parts.

The couplings agree. Their Table~I gives $m^*/m=1+\lambda^Z(0)$ of $9.39$, $11.02$, $13.92$, $16.91$, $24.03$, and $34.36$ at $I=0.97$, $0.98$, $0.99$, $0.995$, $0.999$, and $0.9999$; the present model gives $1+\lambda_Z(0)=9.93$, $11.57$, $14.49$, $17.48$, $24.61$, and $34.93$ at the same $s$, and their kernels, evaluated in our code, reproduce all six of their values to every quoted digit. Their pairing coupling at $I=0.95$ is $\lambda^\Delta=1.0$ (their Sec.~IV); their kernel in our code gives $1.001$ and Eq.~(\ref{eq:j}) gives $\lambda_1(0)=0.989$. Their asymptotic statement $\lambda^Z(0)\to3\lambda^\Delta(0)$ as $I\to1$ is Eq.~(\ref{eq:lambdaZ}) with $P_1(1)=1$, and their explanation of why $T_c$ vanishes at $I=1$ is the one given in Sec.~\ref{sec:magnetic}.

The transition temperatures do not agree. Their Table~I gives $T_c/T_F=3$, $5$, $7$, $8$, $7$, and $4\times10^{-4}$ at the six values of $I$ above; the present calculation at $\omega_c=E_F$ gives $1.6$, $2.4$, $3.6$, $4.1$, $3.6$, and $2.4\times10^{-5}$ (Table~\ref{tab:LV}). The ratio is $17$--$21$ and is nearly constant across the range. Replacing Eq.~(\ref{eq:j}) by their two-channel kernels in our code raises $T_c$ by $17$--$62\%$ (last column of Table~\ref{tab:LV}), which is the effect of the regular part of the interaction on the exponent ($5.45$ versus $5.21$ for $(1+\lambda_Z)/\lambda_1$ at $I=0.99$) and on the prefactor; with their kernels the remaining ratio is $12$--$16$. Since the static couplings then agree exactly, the remaining difference is in the frequency-dependent part of the solution. Factoring out the static exponent, their effective cutoff is ``of order $T_F/10$'' (their Sec.~III), whereas the present solution with their kernels corresponds to $\omega_{\rm eff}\simeq T_c e^{(1+\lambda_Z)/\lambda_1}\simeq9\times10^{-3}E_F$ at $I=0.99$; a uniform rescaling of the frequency argument of the kernels changes $T_c$ in proportion, so the factor would require the paramagnon frequency scale in their solution to be $12$--$16$ times ours. The same factor appears in the $^3$He regime: with their prescription $Z(\omega)=1+\tfrac12\lambda^Z(\omega)$ (their Sec.~IV), at $I=0.948$--$0.972$ they obtain $T_c/T_F=4.9$--$8.7\times10^{-3}$ (their Table~III), and the present code with the same prescription gives $2.4$--$4.5\times10^{-4}$, with $Z(0)=4.4$--$5.6$ against their $4.2$--$5.5$. The factor lies in the frequency-dependent part of the solution; whether it originates in the frequency argument of the kernels or in the numerics we have not determined. Their solution used $256$ Matsubara frequencies on a uniform grid and is described by them as incompletely converged in parts of the range; since a truncated matrix with the normal sum untruncated, which is their Eq.~(3.10b), gives a lower bound on $T_c$, as they note and as the interlacing argument of Sec.~\ref{sec:window} shows, incomplete convergence cannot account for their values being the higher ones. The present transition temperatures were reproduced from the equations of Secs.~\ref{sec:model}--\ref{sec:eqs} by an independent implementation, their convergence is documented in the Appendix, and the angular quadrature of the kernels changes $T_c$ by less than $10\%$ when reduced to eight points.

\begin{table}
\caption{Comparison with Levin and Valls \cite{Levin1978} (LV). $Z_0=1+\lambda_Z(0)$ and $T_c$ in units of the bare Fermi temperature; LV values from their Table~I. $T_c$ is the present calculation with Eq.~(\ref{eq:j}) at $\omega_c=E_F$; $T_c^{\rm DE}$ uses their two-channel kernels in the present code, for which $Z_0$ equals $Z_0^{\rm LV}$ to the digits shown.}
\label{tab:LV}
\begin{ruledtabular}
\begin{tabular}{cccccc}
$I$ & $Z_0^{\rm LV}$ & $Z_0$ & $T_c^{\rm LV}$ & $T_c$ & $T_c^{\rm DE}$\\
\hline
0.97 & 9.39 & 9.93 & $3\times10^{-4}$ & $1.6\times10^{-5}$ & $2.6\times10^{-5}$\\
0.98 & 11.02 & 11.57 & $5\times10^{-4}$ & $2.4\times10^{-5}$ & $3.6\times10^{-5}$\\
0.99 & 13.92 & 14.49 & $7\times10^{-4}$ & $3.6\times10^{-5}$ & $4.8\times10^{-5}$\\
0.995 & 16.91 & 17.48 & $8\times10^{-4}$ & $4.1\times10^{-5}$ & $5.2\times10^{-5}$\\
0.999 & 24.03 & 24.61 & $7\times10^{-4}$ & $3.6\times10^{-5}$ & $4.4\times10^{-5}$\\
0.9999 & 34.36 & 34.93 & $4\times10^{-4}$ & $2.4\times10^{-5}$ & $2.8\times10^{-5}$\\
\end{tabular}
\end{ruledtabular}
\end{table}

For $^3$He, their unmodified model, with $I$ fixed from the measured $A_1^a$, gives $I=0.997$--$0.9999$ across the pressure range, $T_c$ of the observed magnitude, $m^*/m\simeq20$--$34$ against the measured $3$--$5.5$, and the wrong pressure dependence; with $Z(\omega)$ halved, $I$ moves to $0.95$--$0.97$, $m^*/m$ to $4$--$5.5$, and $T_c/T_F$ to $5$--$9\times10^{-3}$ against the measured $0.6$--$2.5\times10^{-3}$ on the same bare-$T_F$ scale (their Table~II). In Ref.~\cite{Levin1979} the cutoff $\omega_c=0.1T_F$ is an input to the phenomenological interaction, and $T_c=1.5\,\omega_c e^{-1.1/\lambda}$ with $\lambda$ fixed from the measured Landau amplitudes. The halving of $\lambda^Z$ is the repair discussed at the end of Sec.~\ref{sec:coupling}; they attribute it to vertex corrections. With the present prefactor and Eq.~(\ref{eq:j}) the same procedure gives $T_c$ of $0.2$--$0.5\times10^{-3}T_F$, a factor $2$--$6$ below experiment rather than $3$--$8$ above it. In the classification of Sec.~\ref{sec:coupling}, the unmodified 1978 calculation is of the third kind, the rescaled one of the second, and Refs.~\cite{Levin1979} and \cite{Patton1975} of the first.

The comparison with plasmon-mediated pairing \cite{DasSarma2026} is direct at the level of the eigenvalue equation. In both cases a dynamically generated interaction couples fermionic frequencies, the transition is determined by the largest pairing eigenvalue, and the dependence on a fermionic window can be examined without replacing the interaction by a guessed attractive constant. In the triplet paramagnon model the low-frequency $p$-wave projection is attractive, so restricting the window preserves the attraction and reduces its logarithmic phase space; in the $s$-wave Coulomb problem an instantaneous repulsion and a retarded attraction compete within the same angular channel, and the window can alter their balance. The window question therefore matters in the Coulomb problem and much less here. The spin factor of Eq.~(\ref{eq:three}) is the second difference: the factor three in the normal kernel survives when the triplet projection is taken, and it supplies a suppression mechanism absent for a scalar interaction with identical pairing and normal contractions.

\section{Implications for two-dimensional systems}
\label{sec:2d}

Spin-fluctuation exchange has been invoked as the pairing mechanism for the superconductivity observed in rhombohedral trilayer graphene and its thicker relatives \cite{Zhou2021SC,Zhou2021HM,Ghazaryan2021}, where superconductivity appears adjacent to spin- and valley-polarized isospin phases. The two-dimensional parabolic-band Lindhard function is simple enough that the static part of the problem can be done in closed form; the frequency-dependent two-dimensional eigenvalue problem is not solved here, and we do not quote a two-dimensional $T_c$. Each of the ingredients that make the three-dimensional calculation give a small $p$-wave $T_c$ is present or stronger in two dimensions, and the parabolic-band paramagnon kernel has no $p$-wave attraction at any frequency.

\subsection{Absence of static angular structure}

The static two-dimensional Lindhard function \cite{Stern1967}, normalized as in Sec.~\ref{sec:model}, is
\begin{equation}
L_{2D}(q,0)=\begin{cases}1,&q\le2,\\ 1-\sqrt{1-4/q^2},&q>2,\end{cases}
\label{eq:L2d}
\end{equation}
in units of $k_F$. On the Fermi surface the momentum transfer satisfies $q\le2$, so $L_{2D}(q,0)=1$ identically there. The static Stoner-enhanced interaction, Eq.~(\ref{eq:j}) with $L_{2D}$, is then a constant on the Fermi surface,
\begin{equation}
j_{2D}(q,0)=\frac{\eta s^2}{2(1-s)},\qquad 0\le q\le2 .
\end{equation}
The angular projections in two dimensions are $\lambda_\ell=(1/\pi)\int_0^\pi d\theta\cos(\ell\theta)\,j(2\sin(\theta/2))$, and for a constant integrand every $\ell\ge1$ projection vanishes:
\begin{equation}
\lambda_1^{2D}(0)=0,\qquad\lambda_Z^{2D}(0)=3\lambda_0^{2D}(0)=\frac{3\eta s^2}{2(1-s)} .
\label{eq:l2d}
\end{equation}
The entire Stoner enhancement sits in the $\ell=0$ channel, which is exactly the channel that feeds the normal self-energy and is projected out of the triplet pairing kernel. The static attraction that drives the three-dimensional calculation, namely the contrast between $L(0,0)=1$ and $L(2,0)=1/2$ in Eq.~(\ref{eq:static}), does not exist in two dimensions. The only angular structure of the static two-dimensional interaction is the nonanalytic behavior at $q=2$ in Eq.~(\ref{eq:L2d}), which is the Kohn anomaly. For a weak short-range interaction, pairing from the Kohn anomaly is the Kohn--Luttinger mechanism, and in two dimensions it is a high-order effect: the second-order kernel is analytic on the Fermi surface, and odd-$\ell$ attraction first appears at third order \cite{Chubukov1993}. A Stoner-enhanced parabolic-band paramagnon therefore has no static odd-$\ell$ attraction in two dimensions, while the normal self-energy of Eq.~(\ref{eq:l2d}) is present in full at the static level. This removes the term that dominates the gap equation in three dimensions; the finite-frequency kernel is considered next.

\subsection{Dynamics, stiffness, and the self-energy}

For $u\ll q\ll1$ the two-dimensional response on the imaginary axis is
\begin{equation}
L_{2D}(q,u)\simeq1-\frac{u}{\sqrt{u^2+4q^2}}\simeq1-\frac{u}{2q},
\end{equation}
so the Stoner denominator is
\begin{equation}
1-sL_{2D}\simeq r+\frac{su}{2q} .
\label{eq:HM2d}
\end{equation}
Equation~(\ref{eq:HM2d}) has Landau damping and no momentum stiffness. The $q^2$ term that appears in the three-dimensional Eq.~(\ref{eq:HM}) and that defines the Hertz--Millis critical dynamics is absent, because the two-dimensional static bubble is flat. In the Hertz--Millis description of a two-dimensional ferromagnetic quantum critical point the stiffness is an input supplied by the lattice or by the finite range of the interaction; it is not generated by the parabolic-band Lindhard function.

The frequency dependence does generate a nonzero $\lambda_1(u)$ at finite $u$, and its sign is negative. Landau damping reduces $L_{2D}(q,u)$ most at small $q$, so at any $u>0$ the interaction $j_{2D}(q,u)$ is smaller for forward than for backward scattering, and the $p$-wave projection, computed below, is negative. With the exact two-dimensional response on the imaginary axis, $L_{2D}(q,u)=1-\mathrm{Re}\sqrt{(x+iy)^2-1}/x$ with $x=q/2$ and $y=u/2q$, the $p$-wave projection of Eq.~(\ref{eq:j}) at $s=0.95$ is $\lambda_1^{2D}(u)=-0.02$, $-0.07$, $-0.13$, $-0.14$, and $-0.10$ at $u=10^{-3}$, $10^{-2}$, $0.1$, $0.3$, and $1$, and it is negative at every $u$ for every $s$. The higher odd harmonics are not uniformly negative at high frequency; their effect is not calculated. The same mechanism is what makes the three-dimensional $\lambda_1(u)$ decrease with $u$ and change sign (Fig.~\ref{fig:kernels}); in two dimensions there is no static forward peak to start from. The parabolic-band Stoner paramagnon therefore supplies no $p$-wave attraction in two dimensions at any frequency, while it supplies the full normal self-energy $\lambda_Z^{2D}(0)$ of Eq.~(\ref{eq:l2d}), which is $7$--$150$ over $s=0.85$--$0.99$. A $p$-wave instability in this model could arise only from a gap that changes sign in frequency on a repulsive kernel, the route by which the Coulomb pseudopotential is reduced in phonon superconductors; whether that route gives a nonzero $T_c$ here requires the two-dimensional eigenvalue solution. Raines and Chubukov \cite{Raines2026} have analyzed pairing in the two-dimensional parabolic-band paramagnet with a weak stiffness $bq^2$ added to the paramagnon propagator, generated beyond the bubble. In the paramagnetic phase they omit the fermionic self-energy and the thermal $m=n$ term, so their scale $T^*$ characterizes the zero-temperature pairing problem rather than a transition temperature. They find a triplet scale proportional to $(bk_F^2)^{1/2}$, parametrically small relative to phenomenological models with a strongly dispersing paramagnon and vanishing with the stiffness, with a gap function that changes sign on the Matsubara axis; this is the small-stiffness limit of the model with stiffness introduced next. Their odd-parity attraction in the ferromagnetic phase arises from two-magnon exchange, a different mechanism.

In the stiffness-free parabolic-band model the critical behavior is that of pure Landau damping. If a stiffness $\kappa q^2$ is added to Eq.~(\ref{eq:HM2d}), from a lattice or from a finite-range interaction, the static interaction acquires a forward peak and a nonzero $\lambda_1(0)$, and the model becomes a two-dimensional version of the three-dimensional one. In that second model the dynamical exponent is $z=3$, the critical normal self-energy is the non-Fermi-liquid $\Sigma(i\omega)\propto\omega^{2/3}$ rather than the marginal $\omega\ln\omega$ of three dimensions, and away from criticality the static couplings diverge as $r^{-1/2}$ rather than $\ln(1/r)$ because the angular measure is $d\theta$ rather than $q\,dq$. In the model with stiffness the singular parts of $\lambda_0$ and $\lambda_1$ coincide because $\cos\theta\to1$ in the forward direction, the normal kernel carries the factor three, and the exponent tends to $3$ in the critical limit. The thermal term of Sec.~\ref{sec:eqs} does not cancel in either model. These are the ingredients analyzed near a two-dimensional ferromagnetic quantum critical point in Refs.~\cite{Roussev2001,Chubukov2003}, where the second-order triplet transition is suppressed by the critical self-energy and the thermal term, and the system escapes, if at all, through a first-order transition. For the model with stiffness, Monthoux and Lonzarich \cite{Monthoux2001} solved the Eliashberg equations with a lattice parametrization of the fluctuation propagator and the self-energy retained, and found the $p$-wave $T_c$ larger in two dimensions than in three at comparable parameters, which is the $r^{-1/2}$ versus $\ln(1/r)$ weight of the forward peak noted above; their propagator contains the stiffness by construction, so their result does not bear on the stiffness-free parabolic band.

\subsection{Frequency window versus vertex corrections}

The transition temperature of the one-loop model has the form $T_c\simeq\omega_{\rm eff}\exp(-1/\lambda_{\rm eff})$ with $\lambda_{\rm eff}=\lambda_1/(1+\lambda_Z)$. In three dimensions $\lambda_{\rm eff}$ is $0.074$--$0.18$ over the physical range and is bounded by $1/3$ at any enhancement, by the spin factor, so $T_c/\omega_{\rm eff}$ lies between $e^{-5}$ and $e^{-13}$. In two dimensions the static $\lambda_1$ vanishes for a parabolic band and the finite-frequency $\lambda_1(u)$ is negative, so $\lambda_{\rm eff}$ is not defined.

The prefactor $\omega_{\rm eff}$ is set by the frequency range over which $\lambda_1(u)$ is attractive. Figures~\ref{fig:kernels} and \ref{fig:cutoff} show that this range closes at $u\sim0.1$ and that $\lambda_1$ is repulsive beyond $u\sim1$, so extending the fermionic window to $E_F$ or $2E_F$ adds basis states on which the kernel is mostly repulsive and the eigenvalue responds weakly (Fig.~\ref{fig:sensitivity}). The corresponding window dependence in two dimensions requires solution of the two-dimensional gap equation. For electron-phonon superconductors the cutoff is the Debye energy, a scale external to the electrons, and Migdal's theorem makes the vertex corrections parametrically small at that scale, so the two questions are tied together. Here they are separate.

\subsection{Flavor factor for isospin fluctuations}

In rhombohedral graphene the relevant fluctuations are of the combined spin and valley isospin, approximately SU(4). The factor three in Eq.~(\ref{eq:three}) is the SU(2) value of a general flavor factor, and it grows with the number of flavors. For an exchange interaction $-J'\sum_aT^a_1T^a_2$ over the $N^2-1$ generators of SU($N$), normalized as $\mathrm{Tr}\,T^aT^b=\delta^{ab}/2$ so that $T^a=\sigma^a/2$ at $N=2$, the Fock contraction gives the quadratic Casimir
\begin{equation}
\sum_aT^aT^a=\frac{N^2-1}{2N}\,\mathbb{1},
\end{equation}
while the two-particle flavor-symmetric channel, which is the channel that pairs with an odd orbital wave function, has
\begin{equation}
\sum_aT^a_1T^a_2\Big|_{\rm sym}=\frac{N-1}{2N} .
\end{equation}
The ratio of the normal kernel to the odd-parity pairing kernel is therefore
\begin{equation}
\frac{\lambda_Z}{\lambda_0^{\rm pair}}=\frac{N^2-1}{N-1}=N+1 ,
\label{eq:Nplus1}
\end{equation}
which is $3$ for SU(2) and $5$ for SU(4). The static exponent becomes $[1+(N+1)\lambda_0]/\lambda_1$. The flavor degeneracy that is invoked to justify a large-$N$ treatment of the fluctuation exchange is the same degeneracy that increases the self-energy suppression of the odd-parity pairing it produces. In a large-$N$ scaling in which the one-loop treatment becomes controlled, the odd-parity exponent grows linearly with $N$. The result $N+1$ holds for equal exchange in all SU($N$) generators and pairing in the flavor-symmetric representation. Whether the fluctuations in a given rhombohedral graphene phase have that content is a separate question. A phase with broken flavor symmetry has fewer soft generators and a smaller factor; with a single soft generator and equal-flavor pairing the factor is one.

\subsection{The numbers for rhombohedral graphene}

Superconductivity in rhombohedral trilayer graphene appears at carrier densities of order $10^{11}$--$10^{12}$~cm$^{-2}$ in bands with large effective mass, so that the Fermi energy is of order one to a few meV, and the observed transition temperatures are of order $0.1$~K \cite{Zhou2021SC}, and larger in thicker rhombohedral stacks. With $1$~meV $=11.6$~K, a transition at $0.1$~K with $E_F=1$--$3$~meV is $T_c/E_F\simeq3\times10^{-3}$--$9\times10^{-3}$; the thicker stacks require up to a few times $10^{-2}$. The maximum ratio the one-loop mechanism produces in three dimensions, near the magnetic instability, is $4\times10^{-5}$ (Fig.~\ref{fig:magnetic} and Table~\ref{tab:LV}); at enhancements consistent with a Fermi-liquid normal state, $s=0.85$--$0.92$, it is $6\times10^{-8}$--$2\times10^{-6}$. The three-dimensional maximum is two to three orders of magnitude below the observed ratio, and the Fermi-liquid range three to six orders below it. These are three-dimensional numbers.

Fluctuation-exchange theories obtain such a scale without the normal self-energy; Sec.~\ref{sec:Z} shows what that omission costs in the paramagnon model. The Kohn--Luttinger analysis of annular Fermi surfaces in Ref.~\cite{Ghazaryan2021}, which solves the linearized gap equation with an RPA-screened interaction, omits the self-energy in the same way, although it is not the SU(2) Stoner-paramagnon model of this paper. As in Sec.~\ref{sec:coupling}, the self-energy from the screened interaction is of the same order as the pairing kernel built from it, and at $N=4$ and $r_s$ of order unity there is no parameter that makes the omitted term small \cite{DasSarma2026}. The only controlled route to pairing from repulsion is Kohn--Luttinger at weak coupling, and at the $r_s$ of the superconducting densities that regime does not exist.

Two further features of the actual system bear on the premise of the mechanism. The isospin transitions in rhombohedral graphene adjacent to the superconducting regions are first order \cite{Zhou2021HM}, with discontinuous changes of the Fermi-surface degeneracy. A first-order transition cuts off the critical softening of the Stoner propagator; finite-energy isospin fluctuations exist on either side of it, but the critical limit $s\to1$ of Fig.~\ref{fig:magnetic} is not reached, and the first-order character of the transition does not by itself say how close to $s=1$ the accessible enhancement comes. At the relevant densities the interaction parameter $r_s$ is large, so that the random-phase-approximation bubble from which the paramagnon is constructed is not a controlled description of the normal state. Band-structure features specific to rhombohedral graphene, in particular the $|k|^3$ dispersion, trigonal warping, and the annular Fermi surfaces near the van Hove singularity, restore static momentum dependence to the bubble that the parabolic band lacks, and they define the symmetry classification of the allowed pairing channels, which is the part of the fluctuation-exchange analysis that does not depend on the approximation. They supply no small parameter.

\subsection{Disorder}

A $p$-wave state with $T_c/E_F\sim10^{-5}$ or smaller is destroyed by nonmagnetic disorder through Abrikosov--Gorkov pair breaking unless the elastic scattering rate satisfies $1/\tau\lesssim T_c$, i.e., $E_F\tau\gtrsim10^5$. $E_F\tau$ of order $10^5$ is far beyond values reported for graphene devices. If the two-dimensional odd-parity scale is as small as the three-dimensional one-loop values, it lies below the disorder threshold for the existence of the state in a real sample.

\section{Conclusions}
\label{sec:conclusions}

We have solved the frequency-dependent pairing problem for one-paramagnon exchange with the full three-dimensional Lindhard response, with the interaction specified independently of any transition temperature and with its normal self-energy retained. The normal self-energy, which enters with spin weight three relative to the triplet pairing kernel, suppresses the transition temperature by three to five orders of magnitude over the couplings studied. The transition temperature is proportional to the frequency window at small window and saturates at a window of order $0.1E_F$; enlarging the window to $E_F$ or beyond does not increase it. The $p$-wave instability exists at every positive window, with an exponentially small scale. Stronger exchange enhancement eventually reduces the transition temperature because the growing static attraction is accompanied by stronger normal renormalization and softer fluctuations, and the exponent is bounded below by the spin factor even where both couplings diverge. The maximum sampled transition temperature is approximately $4\times10^{-5}E_F$, below the $^3$He value for any physical normalization. Levin and Valls solved the same model in 1978; with their kernels the static couplings agree exactly and their transition temperatures are a factor $12$--$16$ larger at each of the six values of $I$ compared; the factor is in the frequency-dependent part of the solution and its origin has not been identified. The paramagnon is an excitation of the same electrons it pairs, so there is no Migdal parameter; the only controlled result for pairing from repulsion is that of Kohn and Luttinger at weak coupling, $^3$He is not in that regime, and no controlled theory of its transition temperature exists.

In two dimensions the ingredients of the suppression are present or stronger. The static two-dimensional Lindhard function is flat on the Fermi surface, so the Stoner-enhanced static interaction of a parabolic band has no odd-$\ell$ projection and the entire static enhancement feeds the self-energy. The finite-frequency $p$-wave kernel of the parabolic band is negative, so the parabolic-band paramagnon supplies no $p$-wave attraction at any frequency, and a $p$-wave instability in that model could come only from a gap that changes sign in frequency on the repulsive kernel. A static attraction requires a stiffness from band structure, a finite-range interaction, or corrections beyond the bubble, and in that model the critical self-energy is a power-law non-Fermi liquid rather than a logarithm. For SU($N$) isospin fluctuations with the full generator content the spin factor three becomes $N+1$. For rhombohedral graphene the observed $T_c/E_F$ exceeds the three-dimensional one-loop maximum by two to three orders of magnitude and the Fermi-liquid range by three to six; the two-dimensional value has not been computed. Fluctuation-exchange transition temperatures of the observed magnitude are obtained without the self-energy, which within this model is the $Z=1$ calculation of Sec.~\ref{sec:Z}.

The calculation is one loop in a model with no small parameter, its next-order correction enters the exponent of $T_c$ and is not computed, and the two-dimensional gap equation is not solved. Within that scope, in three dimensions the normal self-energy generated by the paramagnon exchange removes three to five orders of magnitude from the pairing scale over $s=0.80$--$0.95$, no frequency cutoff restores them, and a paramagnon transition temperature obtained without that self-energy is too large by that factor; in two dimensions the omitted self-energy is larger still and the omission is the same.

\appendix

\section{Numerical implementation and convergence}

\subsection{Angular and frequency quadrature}

The angular integrals in Eq.~(\ref{eq:lambda}) are evaluated by Gauss--Legendre quadrature. The principal window scan uses 200 angular nodes and 1600 positive transfer frequencies, logarithmically distributed from $10^{-16}E_F$ to $200E_F$, with an additional zero-frequency point. Piecewise cubic Hermite interpolation represents each projected kernel. Larger grids are used for the convergence tests and the near-critical scan. The high-frequency form of Eq.~(\ref{eq:integral}) avoids numerical cancellation in Eq.~(\ref{eq:lindhard}).

The identity in Eq.~(\ref{eq:integral}) is independently integrated at 20 combinations of momentum and frequency. The largest absolute difference from the implemented analytic response is $7.9\times10^{-7}$. The momenta are $q=0.02,0.3,1.0,1.9$ and the frequencies are $u=10^{-6},0.01,0.3,3,30$. Both formulas include the same static endpoint limits.

The number of Matsubara frequencies would be enormous at the smallest transition temperatures. We therefore retain the lowest frequencies individually and group the high-frequency tail into blocks. A block contains indices $a\le m<b$. Its total positive-frequency weight is
\begin{equation}
w_{ab}=\pi T(b-a).
\end{equation}
The representative frequency is the harmonic mean,
\begin{equation}
\bar\omega_{ab}=\frac{2\pi T(b-a)}{\psi(b+1/2)-\psi(a+1/2)},
\end{equation}
where $\psi$ is the digamma function. Consequently,
\begin{equation}
\frac{w_{ab}}{\bar\omega_{ab}}=\pi T\sum_{m=a}^{b-1}\frac1{\omega_m}.
\end{equation}
The logarithmic weight is preserved exactly within each block. This is the part of the sum that determines the exponentially small transition temperature; only the slowly varying kernels and self-energy are approximated within a block.

At the upper boundary a terminal Matsubara cell is included with its fractional weight. For $x_c=\omega_c/(2\pi T)$, $N=\lfloor x_c\rfloor$, and $f=x_c-N$, the complete cells have $m=0,\dots,N-1$ and the last cell at $\omega_N$ has weight $f\pi T$. This averages the sharp boundary over one Matsubara spacing and eliminates artificial jumps in the temperature root when a frequency enters the window. The boundary width vanishes with $T$; the continuum window and the low-temperature logarithm are unchanged. The same prescription is used in the full and shell-only comparisons.

With block indices $i,j$ the symmetric matrix becomes
\begin{equation}
A_{ij}=K_{ij}\sqrt{\frac{w_iw_j}{\bar\omega_iZ_i\bar\omega_jZ_j}} .
\end{equation}
The leading eigenvalue is found by a symmetric eigensolver, and a bracketed root search in $\ln T$ locates its crossing through unity. The lower search bound is $T/E_F=10^{-22}$. A missing crossing at that bound is recorded as below the search floor, not as zero temperature.

\subsection{Normal-state sum}

The first 64 terms of Eq.~(\ref{eq:Ztele}) are summed directly. Beyond them a midpoint integral of the interpolated kernel is used. If $h=2\pi T$ and $\omega_n=(n+1/2)h$, the remaining contribution for $n>64$ is approximated by
\begin{equation}
h\sum_{j=65}^{n}\lambda_Z(jh)\simeq\int_{64.5h}^{\omega_n}d\nu\,\lambda_Z(\nu).
\end{equation}
The first terms preserve the exact discrete behavior at low frequency; the integral is evaluated from the analytic antiderivative of the interpolation polynomial. At $s=0.99$ and $T/E_F=3.6\times10^{-5}$, comparison with direct sums through $n=5000$ gives a maximum relative error below $4.6\times10^{-7}$ at the tested indices $n=0,20,80,200,1000,5000$. The equality $Z_0=1+\lambda_Z(0)$ is exact in the implementation.

\subsection{Convergence of the transition temperature}

Three Matsubara grids are compared: 40 exact low-frequency points with block-growth factor 1.16, 80 points with growth factor 1.10, and 160 points with growth factor 1.05. The principal results use the middle grid. At 20 test points spanning $s=0.85$--$0.99$ and $\omega_c/E_F=0.001$--$1$, changing from the middle to the fine grid changes $T_c$ by less than $0.03\%$.

At $s=0.99$ and $\omega_c=0.1E_F$, increasing the angular and transfer-frequency grids gives the results in Table~\ref{tab:conv}, obtained with the fine Matsubara grouping. The remaining discretization error is far smaller than the physical effects reported in the figures.

\begin{table}
\caption{Angular and transfer-frequency convergence at $s=0.99$, $\omega_c=0.1E_F$, with the fine Matsubara grid.}
\label{tab:conv}
\begin{ruledtabular}
\begin{tabular}{ccc}
Angular nodes & Frequency nodes & $T_c/E_F$\\
\hline
100 & 800 & $3.478364\times10^{-5}$\\
200 & 1600 & $3.478007\times10^{-5}$\\
400 & 2400 & $3.477957\times10^{-5}$\\
800 & 4000 & $3.477950\times10^{-5}$\\
\end{tabular}
\end{ruledtabular}
\end{table}

The window scan contains 31 logarithmically spaced windows between $10^{-5}E_F$ and $2E_F$ for each of ten exchange enhancements. Separate calculations resolve the magnetic turnover, the amplitude dependence, the orbital-channel comparison, and the frequency eigenfunctions. The code and numerical output are provided as ancillary files with the arXiv submission.

\begin{acknowledgments}
This work is supported by the Laboratory for Physical Sciences. The author takes full responsibility, and the work received AI assistance from both Anthropic Claude Fable 5 and OpenAI GPT Astra 6 models with extensive crosschecking.
\end{acknowledgments}

\end{document}